# Polarization-Resolved Photophysics of Single Silicon Vacancies in 4H-SiC: Photoexcitation Dynamics and All-Optical Thermometry

Tetsuri Nishikawa[1,2], Hiroshi Abe[3], Takeshi Ohshima[3,4], Naoya Morioka[1,2,a)], Norikazu Mizuochi[1,2,5].

1. Institute for Chemical Research, Kyoto University, Uji, 611-0011, Japan
2. Center for Spintronics Research Network, Kyoto University, Uji, 611-0011, Japan
3. National Institutes for Quantum Science and Technology, Takasaki, 370-1292, Japan
4. Department of Materials Science, Tohoku University, Sendai, 980-8579, Japan
5. International Center for Quantum-field Measurement Systems for Studies of the Universe Particle (QUP), KEK, Tsukuba, 305-0801, Japan

a) Author to whom correspondence should be addressed: morioka.naoya.8j@kyoto-u.ac.jp

**Abstract**

4H polytype silicon carbide (4H-SiC) hosts two types of silicon vacancies, V1 and V2 centers, and V2 has been identified as a spin-active color center of particular interest in quantum technologies owing to its room-temperature spin initialization and readout capabilities and its maintained optical coherence up to 20 K. V1 and V2 have two electronic excited-state configurations, which are associated with orthogonal polarization with each other, as the photoluminescence of the V1 center exhibits two orthogonally polarized zero-phonon lines. While the second excited state of the V2 center has been demonstrated by absorption spectroscopy, its contribution to the photoluminescence is not yet fully understood. To address this issue, we investigate the polarization properties of V2 centers at room temperature, where the population in the second excited state is more significant compared to low-temperature characterization. We find that the fluorescence from the V2 center is preferentially polarized along the *c*-axis, and the fluorescence detection from the *c*-plane, a configuration usually used for room-temperature applications, collects photons from the second excited state. Also, we find the excitation polarization dependence of the fluorescence intensity and the saturation power for the V2 center, suggesting polarization-dependent deshelving and re-excitation from the metastable state to the excited state. Furthermore, we propose and evaluate an all-optical thermometry scheme based on the fluorescence polarization ratio of V2 centers without external magnetic fields, RF irradiation, or spectral analysis. Our findings deepen the understanding of the excited state structure and photophysics of V2 centers toward quantum applications.

# Introduction

Paramagnetic color centers in wide-bandgap semiconductors attract significant interest as a good candidate for quantum applications such as quantum networking[1] and high-sensitivity and high-spatial-resolution quantum sensing[2] due to their excellent optical and spin-coherence properties. 4H-silicon carbide (4H-SiC) is considered an attractive platform for scalable and miniaturized quantum devices due to its high material productivity and the good spin-coherence properties of hosted color centers.[3] For instance, silicon vacancies,[4,5] divacancies,[6] nitrogen-vacancy centers,[7,8] and oxygen-vacancy centers[9–11] are representative of color centers with optically addressable single spins in SiC.

A negatively charged silicon vacancy is one of the promising color centers in SiC for quantum applications. It exhibits high charge stability[4], long spin coherence[4,12], and stable optical transition.[5,13–15] So far, quantum sensing of magnetic field[16] and temperature[17–19] and key technologies for quantum communication, such as spin-photon entanglement,[20] high-fidelity spin readout,[21,22] and fluorescence enhancement[23–26] with photonic structures, have been demonstrated. Also, silicon vacancies can be functionalized in SiC diodes[27–30] for the control of charge state, optical transition frequency, and optical linewidth. In addition, silicon vacancies’ electronic and surrounding nuclear spins are detectable photoelectrically,[31–33] which can provide a pathway for scalable quantum devices on-chip integrated with peripheral electronic circuits.

Toward practical applications, including quantum sensing and communication, it is important to understand the detailed photophysics of color centers. However, the dynamics in the excited state of silicon vacancies are not fully understood. In 4H-SiC, there are two types of silicon vacancies at the hexagonal site (V1 center) and at the quasi-cubic site (V2 center). They both have $C_{3v}$ symmetry along the *c*-axis. They have one ground quartet state (GS) of $^4A_2$[34–36] and two excited electronic quartet states of $^4A_2$ and $^4E$, as shown in Figure 1a, and the transition dipoles associated with two excited electronic states are orthogonal ($E \parallel c$ for $^4A_2 \leftrightarrow {}^4A_2$ and $E \perp c$ for $^4A_2 \leftrightarrow {}^4E$, where $E$ is the electric field vector).[13,36] The coupling of the excited electronic states with vibrations results in polaronic excited states (ESs); the lowest state (ES1) is predominantly formed by $^4A_2$, and the second state (ES2) is by $^4E$.[13] So far, two zero-phonon lines (ZPLs) have been identified in photoluminescence for the V1 center at 862 nm and 858 nm, with nearly orthogonal polarization angles and an energy difference of 4.4 meV,[37] which agrees with the DFT and the optical pure dephasing study.[13,38] The DFT and the temperature dependence of the optical absorption linewidth have suggested the existence of ES2 also for the V2 center with an energy separation by 22 meV[13] from ES1, and the transient absorption spectroscopy revealed the existence of the optical transition between the GS and the ES2, which is 25 meV blueshifted from and has the orthogonal polarization property to the V2 ZPL.[39] However, the effect of ES2 on photoluminescence is not yet understood, as only one ZPL emission has been reported for the V2 center, and its polarization characteristics have not been studied in detail. The large energy separation makes the occupation of ES2 very small at low temperatures, preventing the observation of the photon from ES2. For silicon vacancies in 6H-SiC, which have a similar excited-state structure, Breev et al.[40] have investigated the temperature dependence of the fluorescence polarization using microwave-assisted photoluminescence spectroscopy of ensemble defects, revealing the higher-lying ES contribution to the fluorescence at room temperature. Therefore, the ES2 of V2 centers is also expected to contribute to the fluorescence at room temperature, indicating the importance of understanding the detailed properties for room-temperature applications.

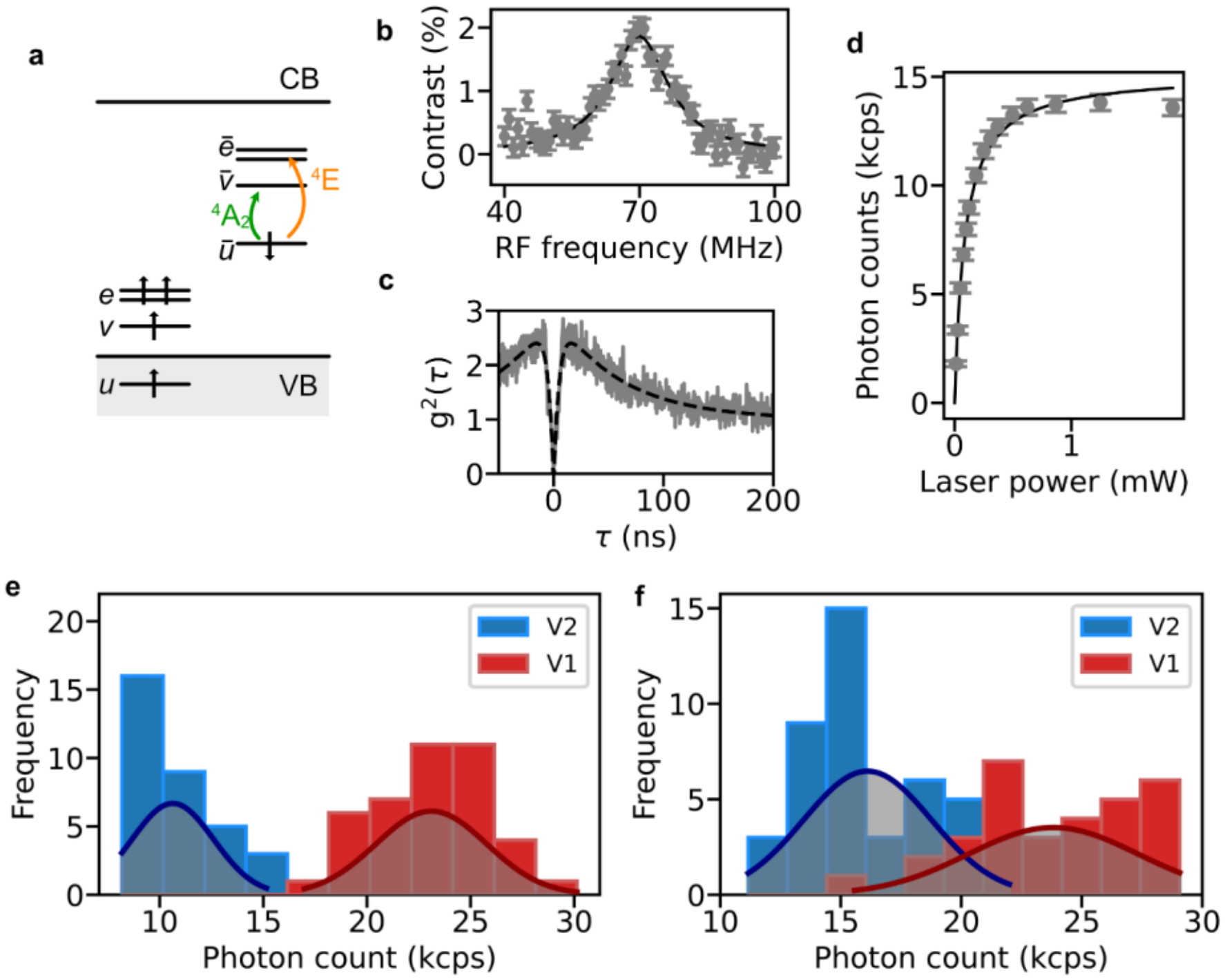

**Figure 1.** Characterization of single silicon vacancies in 4H-SiC. **a** The $^4A_2$ ground electronic state of a silicon vacancy. Green and orange curved arrows depict the one-particle excitation to the $^4A_2$ and $^4E$ excited electronic states, respectively. CB: conduction band, VB: valence band. **b-d** Typical characterization results of a single V2 center in the *c*-plane sample: (b) zero-field ODMR spectrum, (c) autocorrelation function, and (d) laser-power-dependent fluorescence. **e,f** Histograms of the count rates of single silicon vacancies measured from (e) *c*- and (f) *m*-planes, respectively, under 1-mW laser illumination. The shaded regions show the Gaussian distribution based on the mean value and standard deviation (Table 1).

In this study, we investigate the optical properties of single V2 centers at room temperature, where the ES2 occupancy is expected to be high enough to observe fluorescence. We measure single silicon vacancies from the *c*- and *m*-planes and find that V1 and V2 centers have significantly different fluorescent intensities and polarization properties. Also, we find that the V2 center fluorescence has higher intensity with polarization along $E \| c$ than along $E \perp c$, indicating that a V2 center predominantly emits from the ES1 even at room temperature. In addition to emission polarization, we investigate the influence of excitation-laser polarization on the photophysics of V2 centers and find that excitation with polarization along $E \perp c$ enhances the saturation count rate due to a laser-power-dependent deshelving process, as confirmed by our rate-model simulations. Furthermore, we discuss a thermometry technique using the polarization in the V2 center emission.

# Results and Discussion

We used a commercial 50-μm-thick n-type 4H-SiC epitaxial film with a nitrogen concentration of $7 \times 10^{14}$ $cm^{-3}$ grown on a 4° off-axis substrate (Wolfspeed). We created single silicon vacancies by electron irradiation with a fluence of $4 \times 10^{12}$ $cm^{-2}$ at 2 MeV and subsequent annealing at 600 ℃ for 30 min in argon. In addition to the characterization from the epitaxial wafer’s surface (the *c*-plane with 4° miscut), we also observed silicon vacancies from the *m*-plane exposed by cleaving. The samples were mounted to a custom-built confocal laser microscope with a 25-μm-thick copper wire spanning the surface to apply radio-frequency (RF) fields. The excitation laser of 730 nm was illuminated on the samples via an oil-immersion objective lens with NA=1.45 (Nikon Plan Apo lambda 100x) fixed on a three-axis piezo stage, and the laser’s polarization angle was controlled by a half-wave plate (HWP). The fluorescence was collected by the same objective lens, filtered by two long-pass filters with cut-off wavelengths of 830 nm and 900 nm, and finally detected by two avalanche single-photon detectors (Excelitas SPCM AQRH-14 and -16, APDs) after branching by a polarization beam splitter (PBS), which constructs a Hanbury Brown and Twiss interferometer. During autocorrelation measurements, we placed Glan-Thompson prisms between the PBS and APDs to reduce crosstalk noise from breakdown flashes from the APDs. The fluorescence polarization was analyzed by rotating an achromatic HWP (Thorlabs AHWP10M-980) placed before the PBS. For fluorescence spectrum measurements, we used another confocal setup with an objective lens of NA=1.35 (Olympus UPlanSApo 60x oil) and a spectrometer (Princeton Instruments, Acton SP-2358C) with a 150 gr/mm diffraction grating (blaze: 800 nm) and a silicon CCD camera (Princeton Instruments, SPEC-10 100BR/LN). All measurements were performed at room temperature.

We first evaluated the prepared sample. By observing from the *c*-plane, we identified a single V2 center by measuring the optically detected magnetic resonance (ODMR) spectrum and the second-order autocorrelation function $g^2(\tau)$, as shown in Figures 1b and 1c, respectively. Thus, we confirm the existence of single silicon vacancies in the sample. We also measured the laser power dependence of the identified V2 center and obtained the saturation fluorescence of $15.2 \pm 2.0$ kilo counts per second (kcps) and saturation power of $86.6 \pm 3.6$ μW (Figure 1d).

Next, we characterized 74 randomly selected isolated defects in the sample from the *c*-plane, located approximately 6 μm below the surface. We plot the histogram of the observed photon counts in Figure 1e measured at a laser power of 1 mW, at which the fluorescence almost saturates. Here, the laser polarization is $E_{\text{laser}} \parallel a$. We found two groups with different fluorescence intensities. We identify all defects in the less bright group as single V2 centers based on the zero-field ODMR measurements and count rates, as labeled in the histogram in Figure 1e. The defects in the brighter group exhibited no ODMR characteristic of the V2 center. Given the detection spectrum range (900–1060 nm), the defect-creation method, and the annealing temperature,[41] the defects in the brighter group are probably V1 centers. Therefore, we assume the brighter defect to be the V1 center in this study. We also characterized the 74 defects from the *m*-plane with the excitation laser polarization along the *c*-axis. Also, in this characterization, we found that defects exhibiting ODMR (V2 centers) have lower fluorescence intensities than those without ODMR (probably V1 centers) (Figure 1f). The mean and standard deviation of count rates of V1 and V2 centers at 1 mW are summarized in Table 1. Notably, the mean count rate of the V2 centers is higher when observed from the *m*-plane than from the *c*-plane. In contrast, the mean count rate of the V1 centers shows no significant orientation dependence.

**Table 1.** Mean photon count rates and standard deviations of V2 and V1 centers observed from *c*- and *m*-planes under 1 mW laser illumination.

| Observation plane | V2 center (kcps) | V1 center (kcps) |
| --- | --- | --- |
| ***c*-plane** | $10.6 \pm 2.0$ | $23.1 \pm 2.7$ |
| ***m*-plane** | $16.1 \pm 2.7$ | $23.8 \pm 3.5$ |

The observed orientation dependence of the V2 center was further characterized by measuring fluorescence polarization. Using the coordinate axes for the *m*-plane and *c*-plane measurements as illustrated in Figure 2a, the measured polarization of the V2 center's emission obtained from both planes are shown in Figure 2b. By decomposing the linearly polarized components along and perpendicular to the *c*-axis from the fitting analysis, we found that the component polarized along $E \parallel c$ has about threefold higher intensity than that along $E \perp c$. Therefore, the V2 center’s fluorescence mainly originates from ES1 (predominantly $^4A_2 \rightarrow {}^4A_2$ transition) at room temperature. On the other hand, we found that the fluorescence polarization of the V1 center is almost isotropic in both observations from *c*- and *m*-planes (Figure 2c). This indicates that the population distributions of the ES1 and ES2 for a V1 center have no difference at room temperature due to the small energy gap of 4.4 meV.[37]

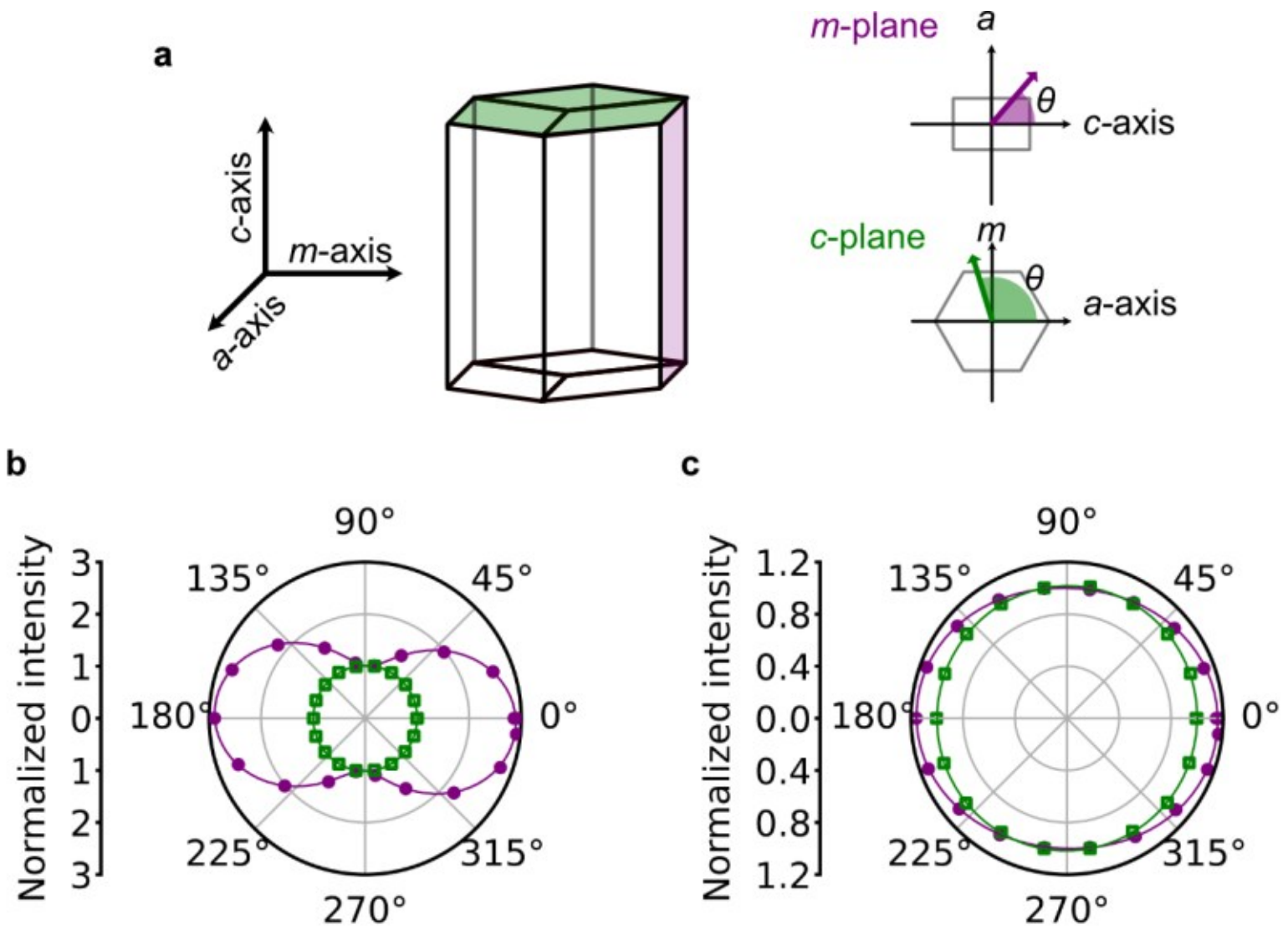

**Figure 2.** Polarization properties of fluorescence emission from silicon vacancies. **a** Measurement condition for light-polarization dependence. (Left): Schematic of a hexagonal crystal with the crystal axes for 4H-SiC. Green and purple shadowed faces are c- and m-planes, respectively. (Right): Experimental conditions of polarization angles against the crystal axes for m- and c-plane samples. **b, c** Polarization distribution of the fluorescence of single silicon vacancies: (b) V2 center and (c) V1 center. Solid purple circles and open green squares are the normalized fluorescence intensities in the m- and c-plane observations, respectively. 0° and 90° correspond to the c- and a-axes in the m-plane observation and the a- and m-axes in the c-plane observation, respectively. Solid lines are fits of $A\cos^2(\theta + \phi) + B\sin^2(\theta + \phi)$, where $A$ and $B$ are intensities of the orthogonal polarization components, and $\phi$ corresponds to the tilt angle of the crystal axis from the optical axis of the setup.

We also compared the fluorescence spectra of V1 and V2 centers obtained from different planes. For V2 centers, we observed a different spectral shape with small peaks at 903 nm and 921 nm for the *c*-plane and *m*-plane measurements (Figure 3a), respectively, evaluated by Lorentzian fitting on a photon energy scale. We found that the peak wavelength of the *m*-plane spectrum is close to the ZPL wavelength at room temperature estimated by extrapolating the temperature-dependent redshift of the V2 ZPL reported by Misiara et al. up to 125 K.[42] Also, the energy difference of 27 meV between the *m*-plane peak (921 nm) and the *c*-plane peak (903 nm) in Figure 3a is consistent with the reported ES energy splitting of 25 meV.[39] Therefore, we attribute the peak at 921 nm in the *m*-plane spectrum to the ZPL originating from the ES1 and the peak at 903 nm in the *c*-plane spectrum to the ZPL from ES2. Similarly, we measured the fluorescence spectra of single V1 centers from the *m*- and *c*-planes (Figure 3b), which is consistent with a spectrum assigned as a V1 center based on the wavelength-dependent excitation rates.[43] Also, we found that both spectra obtained from the *c*- and *m*-planes are almost the same, which can be attributed to the almost equivalent populations of the ES1 and ES2 at room temperature due to the small energy difference. In addition, we observed small peaks in both the *c*-plane and *m*-plane spectra of a V1 center in Figure 3b, and the center wavelength of the *c*-plane peak was estimated as 863 nm. Since the *c*-plane spectrum dominantly originates from the ES2 fluorescence and the *m*-plane spectrum should have contributions from both ES1 and ES2, the small peak in the m-plane spectrum is expected to have a component originating from ES1 in addition to the peak component observed in the c-plane spectrum. Therefore, we fitted the *m*-plane peak with a double-Lorentzian function, where the center of one Lorentzian component was fixed at 863 nm. The obtained center wavelength in the *m*-plane spectrum is 866 nm, which is 5 meV redshifted from 863 nm. These wavelengths are close to the ZPL wavelengths at room temperature estimated by extrapolating the reported temperature dependence up to 125 K,[42] and the energy separation is consistent with the reported value of 4.4 meV.[37] Therefore, we attribute the 863 nm peak to the V1′ ZPL and the 866 nm peak to the V1 ZPL, and these results also confirm that the brighter defects are V1 centers.

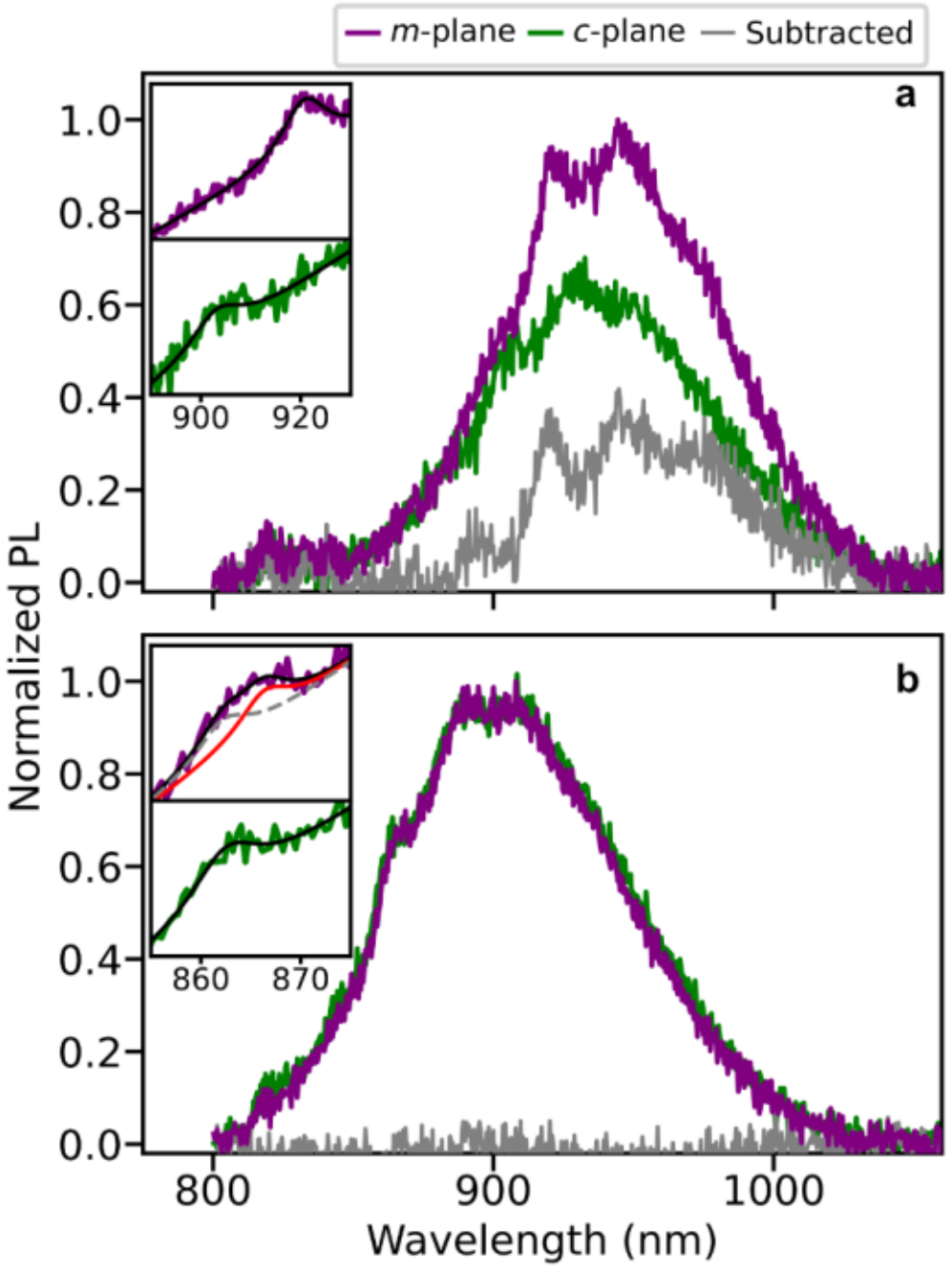

**Figure 3.** Room-temperature fluorescence spectra of single silicon vacancies. **a** V2 center and **b** V1 center, observed from the *m*- and *c*-planes. The insets show the zoom-in view for small peaks of each spectrum. In the insets of a and the bottom one of b, the black lines are the Lorentzian fits plus a linear background. In the top inset of b, the black solid line is a double Lorentzian fit plus a linear background and the solid red and dashed grey lines are single Lorentzian components with the center wavelength of 866 and 863 nm, respectively.

Further, we investigated the effect of the excitation laser's polarization on the fluorescence properties. Figures 4a and 4b show the excitation-polarization-angle dependence of the fluorescence intensity of the V2 and V1 centers, respectively, measured at 200 μW, a power close to the half-saturation power. The V2 center exhibited no excitation polarization dependence when measured from the *c*-plane ($E_{\text{laser}} \perp c$). However, a clear polarization angle dependence was observed when measured from the *m*-plane: a smaller fluorescence intensity for $E_{\text{laser}} \parallel c$ than for $E_{\text{laser}} \perp c$. On the other hand, the V1 center did not show the excitation polarization dependence. To further study the influence of laser polarization on the excitation properties of the V2 and V1 centers, we measured the laser-power dependence of the fluorescence measured from the *m*-plane with $E_{\text{laser}} \parallel c$ and $E_{\text{laser}} \perp c$. For the V2 center, compared to $E_{\text{laser}} \parallel c$, we observed that the excitation with $E_{\text{laser}} \perp c$ not only decreases the saturation power ($P_{\text{sat}}$), which can be affected by the excitation efficiency, but also increases the saturation count rate ($I_{\text{sat}}$), as shown in Figure 4c and Table 2. In contrast, the saturation behavior of the V1 center is unaffected by the excitation polarization. The population distribution between two

ESs can be thermalized by phonon absorption and emission. The rate of thermalization is expected to be on the picosecond scale,[44] as reported on NV centers in diamond.[45] Also, the linewidth of V2 ZPL may reach to 2 THz at room temperature, estimated by the extrapolatation from the reported temperature dependence at low temperatures[13], which indicates the fast phonon absorption on the tens femtosecond scale. Thus, we expect a much faster thermalization rate than the excited-state lifetime of 6 ns[46] and thus the saturation count should be unaffected by laser polarization, unlike the saturation power, which depends on the dipole moment strength.

To interpret the origin of the excitation-polarization-dependent saturation count in the V2 center, we consider the polarization dependence of the deshelving process in the metastable state (MS). Fuchs et al.[47] reported a laser-power-dependent deshelving process, in which the optical excitation can cause deshelving from MS to a higher-lying state. Liu et al.[48] and Hollendonner et al.[49] have studied the deshelving process in detail under resonant excitation. However, the influences of the laser polarization on the deshelving process and the saturation count rate remain unclear. Here, we consider that there are two possible decay paths from the higher-lying state after the optical excitation in the deshelving process: (i) the population recovery to the ES,[48,49] and (ii) the non-radiative relaxation into the GS[47] (Figure 4d). Path (i) was modeled by $k_4$ in Figure 4d, and path (ii) was modeled by assuming that the rate $k_3$ includes two components: (ii-1) direct intersystem crossing from MS to GS and (ii-2) the path through the upper-lying state. To simulate the saturation behavior affected by the deshelving process, we constructed the following rate equations based on the three-level model,

$$\dot{n}_{\mathrm{GS}} = -\gamma_{\mathrm{e}} P n_{\mathrm{GS}} + k_1 n_{\mathrm{ES}} + k_3 n_{\mathrm{MS}}, \tag{1}$$

$$\dot{n}_{\mathrm{ES}} = \gamma_{\mathrm{e}} P n_{\mathrm{GS}} - (k_1 + k_2) n_{\mathrm{ES}} + k_4 n_{\mathrm{MS}}, \tag{2}$$

$$\dot{n}_{\mathrm{MS}} = k_2 n_{\mathrm{ES}} - (k_3 + k_4) n_{\mathrm{MS}}, \tag{3}$$

where $n_{\mathrm{X}}$ $(\mathrm{X} = \mathrm{GS}, \mathrm{ES}, \mathrm{MS})$ is the population of the state X satisfying $\sum_{\mathrm{X}} n_{\mathrm{X}} = 1$, $k_1$, $k_2$, and $k_3$ are the decay rates from the ES to GS, the ES to MS, and the MS to GS, respectively, $k_4$ is the recovery rate from the MS to ES, $\gamma_{\mathrm{e}}$ is the excitation rate per laser power unit, $P$ is the laser power. To model the deshelving process in the simulation, we assumed $k_3$ and $k_4$ as

$$k_{\mathrm{x}} = \gamma_{\mathrm{Dx}} P + k_{\mathrm{x}}^{(0)} \; (\mathrm{x} = 3,4), \tag{4}$$

where $\gamma_{\mathrm{Dx}}$ is the excitation-polarization-dependent deshelving rate per laser power unit and $k_{\mathrm{x}}^{(0)}$ is the spontaneous rate. Here, we used the reported rates[47] of $1/k_1 = 7.8$ ns, $1/k_2 = 16.4$ ns, and $1/k_3^{(0)} = 107$ ns, and set $k_4^{(0)} = 0$. To independently evaluate the impact of path (i) and path (ii) on the fluorescence, we simulated the laser-power-dependent fluorescence emission rate by varying the corresponding $\gamma_{\mathrm{Dx}}$ for each path separately, while setting the rate for the other path at zero as $k_{\mathrm{x}} = k_{\mathrm{x}}^{(0)}$.

As shown in Figure 4e, we found that the saturation parameters exhibit the same trend as a function of $\gamma_{\mathrm{Dx}}/\gamma_{\mathrm{e}}$ in both cases. $I_{\mathrm{sat}}$ monotonically increases as $\gamma_{\mathrm{Dx}}$ increases, while $P_{\mathrm{sat}}$ exhibits a nonmonotonic behavior: $P_{\mathrm{sat}}$ increases as $\gamma_{\mathrm{Dx}}$ increases up to $\gamma_{\mathrm{Dx}}/\gamma_{\mathrm{e}} = 10^{-2}$ and decreases thereafter. Although we cannot determine whether path (i) or path (ii) is dominant based on this simulation, we found that $\gamma_{\mathrm{Dx}}$ should satisfy $\gamma_{\mathrm{Dx}}/\gamma_{\mathrm{e}} > 10^{-2}$ for any polarizations and be larger for $E_{\mathrm{laser}} \perp c$ than for $E_{\mathrm{laser}} \parallel c$ to reproduce our observations. So far, the first-principles study[48] and the experimental investigation[49] have reported that the optically-induced deshelving process occurs under excitation with $E_{\mathrm{laser}} \parallel c$, which are partially consistent with our results but cannot explain the polarization dependence. A recent first-principles study suggested that the optical polarization in the deshelving process is approximately perpendicular to $c$-axis.[50] These results indicate that the optical excitation in the deshelving process occurs with both polarizations of $E_{\mathrm{laser}} \perp c$ and $E_{\mathrm{laser}} \parallel c$, and its efficiency is larger with $E_{\mathrm{laser}} \perp c$ than $E_{\mathrm{laser}} \parallel c$. Therefore, we attribute the increase in the V2 center saturation count rate under the excitation with $E_{\mathrm{laser}} \perp c$ to the deshelving process.

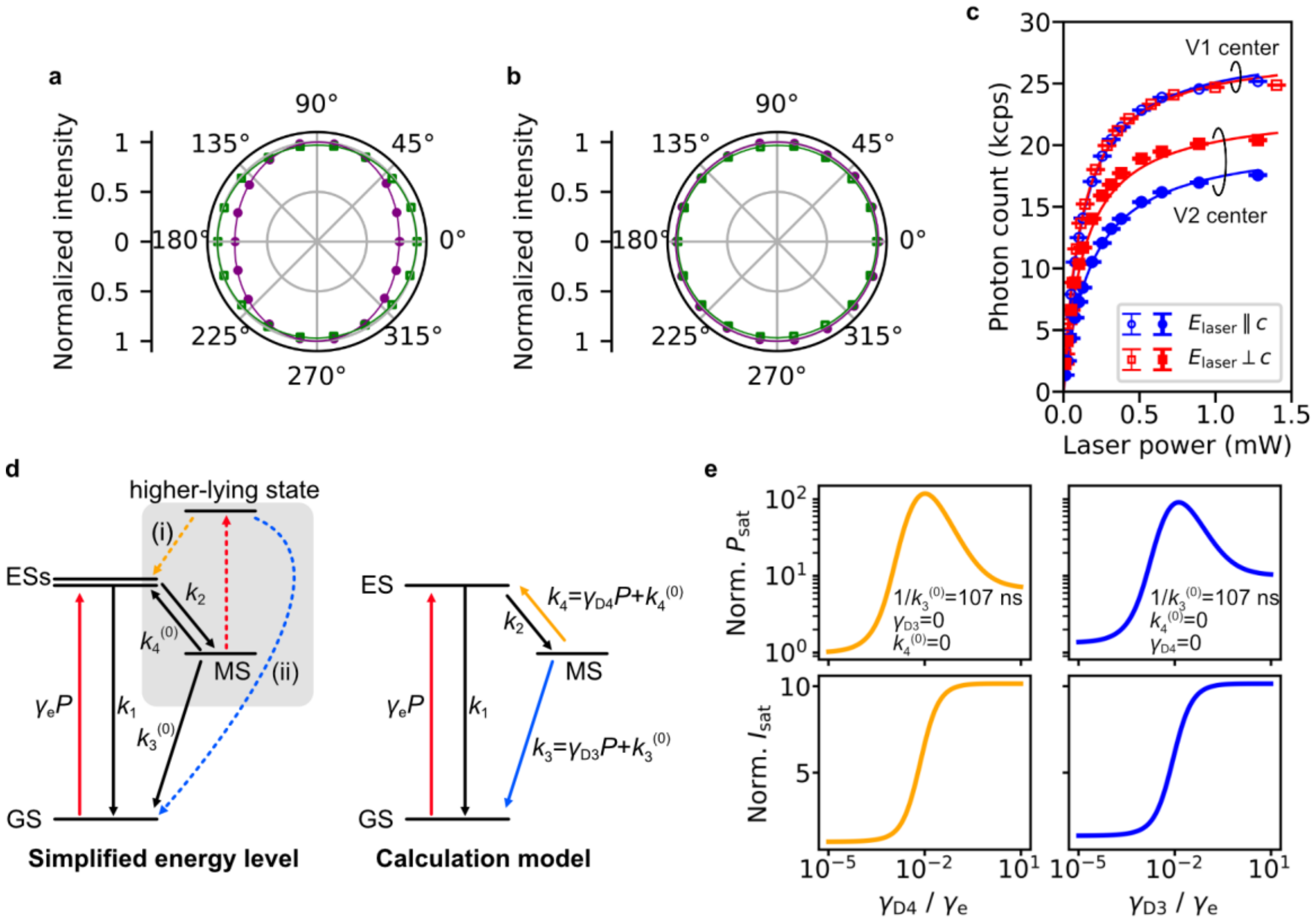

**Figure 4**. Laser-polarization dependence of excitation properties on silicon vacancies. **a, b** Laser-polarization-angle dependence of single silicon vacancies: (a) V2 center and (b) V1 center. Solid purple circles and open green squares depict the normalized intensity observed from the *m*- and *c*-plane, respectively. 0°: *c*-axis and 90°: *a*-axis for the *m*-plane, and 0°: *a*-axis and 90°: *m*-axis for the *c*-plane. Solid lines are the fits of $A\cos^2(\theta + \phi) + B\sin^2(\theta + \phi)$. **c** Laser-power dependence of single V2 and V1 centers with different excitation-laser-polarization angles observed in the *m*-plane. The fit function is $I_{\text{sat}}/(1 + P_{\text{sat}}/P)$, where $I_{\text{sat}}$ and $P_{\text{sat}}$ are the saturation count rate and laser power, respectively, and $P$ is the laser power. The fitting results are listed in Table 2. **d** Energy level diagram of a V2 center: (left) simplified description including the deshelving process and (right) the model for calculation. The solid red and black arrows are the optical excitation and spontaneous transitions in the three-level model, respectively. The dashed arrows are the transition paths in the deshelving process: the red is the optical excitation from the MS to the higher-lying state, and the orange and blue are the decay paths from the higher-lying state in cases (i) and (ii), respectively. The solid blue and orange arrows are modeled transition paths including the deshelving process. **e** Calculated $I_{\text{sat}}$ and $P_{\text{sat}}$ as a function of $\gamma_{\text{Dx}}/\gamma_{\text{e}}$ with laser-power-dependent $k_4$ and $k_3$ for cases (i) and (ii), respectively. The plots are normalized by the simulated values at $\gamma_{\text{Dx}} = 0$[47].

**Table 2.** Laser-polarization-dependent saturation parameters for a single V2 and V1 centers observed from the *m*-plane.

| | Laser polarization | $I_{\text{sat}}$ (kcps) | $P_{\text{sat}}$ (μW) |
| --- | --- | --- | --- |
| **V2 center** | $E_{\text{laser}} \parallel c$ | $20.84 \pm 0.05$ | $187.32 \pm 1.09$ |
| | $E_{\text{laser}} \perp c$ | $23.35 \pm 0.04$ | $141.11 \pm 0.72$ |
| **V1 center** | $E_{\text{laser}} \parallel c$ | $28.26 \pm 0.04$ | $123.31 \pm 0.50$ |
| | $E_{\text{laser}} \perp c$ | $27.83 \pm 0.03$ | $118.77 \pm 0.46$ |

Finally, we discuss an all-optical thermometry observing the polarization of V2 center emission from the crystal plane where the *c*-axis lies, the *m*- or *a*-face. Previous studies have demonstrated the V2-center thermometer by using fluorescence decrease in the vicinity of the ES level anticrossing (ESLAC)[17] or ODMR in the ES[18,19] utilizing the temperature dependence of the ES zero-field splitting. These methods require a precisely aligned magnetic field[17] or high-power RF irradiation,[18,19] which may have difficulty in practical applications. On the other hand, the ES population distributions depend on temperature[37] and then should modulate the intensity ratio $r_{\text{PL}}$ of the polarization components $E \parallel c$ over $E \perp c$ like silicon vacancies in 6H-SiC,[40] enabling temperature sensing in the absence of a magnetic field and RF. Further, this method does not require the highly resolved spectral analysis used for all-optical thermometry using silicon-vacancy (SiV) centers[51] and germanium-vacancy (GeV) centers[52] in diamond, which may be another advantage.

The photon count rates of polarization components along $E \parallel c$ ($\Gamma_{\parallel}$) and $E \perp c$ ($\Gamma_{\perp}$) originating from the ESx (x=1,2) are described as $\Gamma_{\parallel}(\text{ESx}) = P_{\parallel}\mu_{\text{A}}^2 c_{\text{A}}^2(\text{ESx})\rho_{\text{ESx}}$ and $\Gamma_{\perp}(\text{ESx}) = P_{\perp}\mu_{\text{E}}^2 c_{\text{E}}^2(\text{ESx})\rho_{\text{ESx}}$, respectively, where $P_{\parallel/\perp}$ is a product of photon collection efficiency and internal quantum efficiency of each polarization component, $\mu_{\text{A/E}}$ is a strength of the transition-dipole moment of the $^4A_2 \leftrightarrow {}^4A_2$ ($^4A_2 \leftrightarrow {}^4E$) transition, $c_{\text{A/E}}(\text{ESx})$ is the contribution factor of the $^4A_2$ ($^4E$) electronic state in the ESx, and $\rho_{\text{ESx}}$ is the population distribution of the ESx satisfying $\rho_{\text{ES1}} + \rho_{\text{ES2}} = 1$. Under the condition of $P_{\parallel} = P_{\perp}$, $r_{\text{PL}}$ is written as:

$$r_{\text{PL}} = \frac{\Gamma_{\parallel}(\text{ES1}) + \Gamma_{\parallel}(\text{ES2})}{\Gamma_{\perp}(\text{ES1}) + \Gamma_{\perp}(\text{ES2})} = \frac{\mu_{\text{A}}^2}{\mu_{\text{E}}^2} \frac{c_{\text{A}}^2(\text{ES1})\rho_{\text{ES1}} + c_{\text{A}}^2(\text{ES2})\rho_{\text{ES2}}}{c_{\text{E}}^2(\text{ES1})\rho_{\text{ES1}} + c_{\text{E}}^2(\text{ES2})\rho_{\text{ES2}}}. \tag{5}$$

Here, we assume that $\rho_{\text{ESx}}$ accords with the Boltzmann distribution, i.e. $\rho_{\text{ES1}}/\rho_{\text{ES2}} = \exp(\Delta E/k_{\text{B}}T)$ where $k_{\text{B}}$ and $T$ are the Boltzmann constant and temperature. We set $\Delta E = 27$ meV for V2 centers and 5 meV for V1 centers from our experiments and used the reported contribution factors.[13] From our experimental $r_{\text{PL}} = 2.9$ and 1.2 for single V2 and V1 at $T = 292$ K, respectively, we extracted $\mu_{\text{A}}^2/\mu_{\text{E}}^2 = 1.04$ and 1.13 for V2 and V1 centers. Based on these parameters, the temperature dependence of $r_{\mathrm{PL}}$ for single V2 and V1 centers and ensemble silicon vacancies are calculated as shown in Fig. 5a. Further, we evaluated the temperature sensitivity $\eta$ of this thermometry, given by

$$\eta = \sigma_{r_{\mathrm{PL}}} / \left| \frac{dr_{\mathrm{PL}}}{dT} \right|, \tag{6}$$

where $\sigma_{r_{\mathrm{PL}}}$ is the standard deviation of $r_{\mathrm{PL}}$. In the case of an ensemble system, containing respective ten thousand V1 and V2 centers with average count rates of 24 and 16 kcps, respectively, we estimated $\eta \sim 90\ \mathrm{mK}/\sqrt{\mathrm{Hz}}$ around room temperature as a photon-shot-noise-limited sensitivity (Figure 5b), which is comparable to the reported V2-thermometer sensitivity of $100\ \mathrm{mK}/\sqrt{\mathrm{Hz}}$ obtained by measuring fluorescence changes near the ESLAC.[17] Also, we calculated $\eta \sim 6\ \mathrm{K}/\sqrt{\mathrm{Hz}}$ for a single V2 center with the near-saturation count rate of 16 kcps, and this sensitivity is similar to those estimated for single SiV and GeV centers in bulk diamond based on ensemble measurements.[51,52] Thus, together with technical simplicity, the thermometry using polarized fluorescence of V2 centers is expected to be a promising alternative to other technique and systems. We propose that $\eta$ can be further improved by the preferential fabrication of V2 centers using the *m*-face[53,54] and by filtering out the V1 center fluorescence to decrease $\sigma_{r_{\mathrm{PL}}}$ and increase $|dr_{\mathrm{PL}}/dT|$, in addition to improving photon detection efficiency and increasing the number of contributing defects.

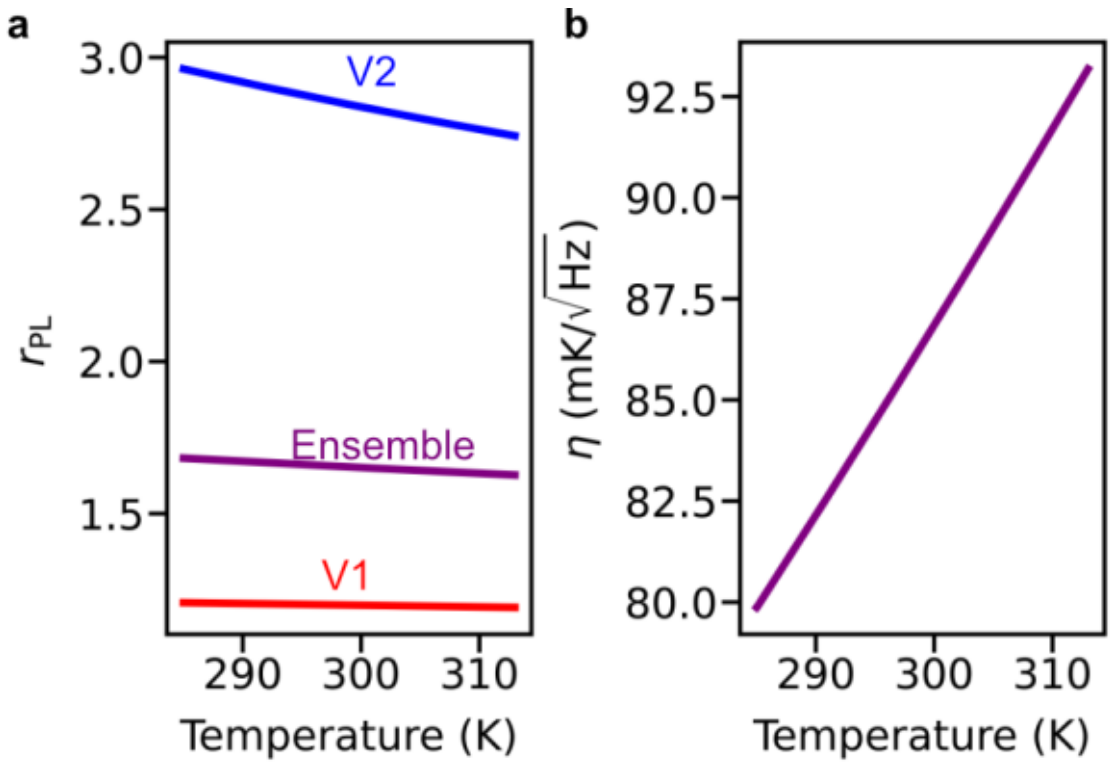

**Figure 5.** All-optical thermometry using polarized fluorescence emission of silicon vacancies. **a** Calculated temperature dependence of $r_{\mathrm{PL}}$ for single V2 and V1 centers and their ensembles. **b** Calculated temperature sensitivity of ensemble silicon vacancies with ten thousand V2 and V1 centers.

# Conclusion

In summary, we evaluated the photophysics of silicon vacancies in terms of the polarization of the optical transition by measuring from the *c*- and *m*-planes at room temperature. We found that a V1 center has a higher fluorescence intensity than a V2 center observed by silicon APDs in the 900–1060 nm spectral range, and the intensity difference enables distinguishing single V1 and V2 centers without ODMR measurements. Also, we found that a V2 center has a three-fold higher fluorescence intensity along the polarization of $E \parallel c$ than the $E \perp c$ while a V1 center has the same intensity in both polarizations. In addition, we observed that the saturation count rate of the V2 center increases with the excitation in the polarization of $E_{\text{laser}} \perp c$ compared with $E_{\text{laser}} \parallel c$ due to its deshelving process. These results indicate that the observation from the *m*- or *a*-planes with the $E_{\text{laser}} \perp c$ excitation increases the ODMR contrast of ensemble systems because the fluorescence intensity of V2 centers increases while that of V1 centers remains unchanged, which contributes to improving the quantum-sensor sensitivity. Furthermore, we evaluate the potential of an all-optical thermometry technique using V2 center fluorescence polarization without external magnetic fields, RF irradiation, or spectral analysis. We believe that these results will deepen the understanding of the excited-state structure and photophysics of a V2 center toward quantum applications, enabling the development of a high-performance quantum device with efficient usage of the fluorescence signal.

# Author Information

**Corresponding Author**

Naoya Morioka - Institute for Chemical Research, Kyoto University, Uji, 611-0011, Japan; Center for Spintronics Research Network, Kyoto University, Uji, 611-0011, Japan.

Email: morioka.naoya.8j@kyoto-u.ac.jp

**Authors**

Tetsuri Nishikawa - Institute for Chemical Research, Kyoto University, Uji, 611-0011, Japan; Center for Spintronics Research Network, Kyoto University, Uji, 611-0011, Japan.

Hiroshi Abe - National Institutes for Quantum Science and Technology (QST), Takasaki, 370-1292, Japan.

Takeshi Ohshima - National Institutes for Quantum Science and Technology (QST), Takasaki, 370-1292, Japan; Department of Materials Science, Tohoku University, Sendai, 980-8579, Japan.

Norikazu Mizuochi - Institute for Chemical Research, Kyoto University, Uji, 611-0011, Japan; Center for Spintronics Research Network, Kyoto University, Uji, 611-0011, Japan; International Center for Quantum-field Measurement Systems for Studies of the Universe Particle (QUP), KEK, Tsukuba, 305-0801, Japan.

**Author contributions**

TN and NMo conceived the project and designed the experiments. HA and TO performed electron irradiation. TN and NMo performed the thermal annealing and fabricated the cleaved samples. TN conducted the experiments and numerical simulations. TN and NMo analyzed the results and wrote the manuscript. NMo and NMi supervised the research. All authors discussed the results and reviewed the manuscript.

**Notes**

The authors declare no conflict of interest.

# Acknowledgements

We thank Michel Bockstedte for the fruitful discussions. The authors acknowledge the use of Grammarly and ChatGPT (OpenAI) for grammar checks, error correction, and improving text clarity. The authors are responsible for all content and interpretations. This work was partly supported by JSPS KAKENHI (Grant Nos. JP25K01262, JP23K22796, JP23K19120, JP25H00845), MEXT Quantum Leap Flagship Program (MEXT Q-LEAP) (Grant No. JPMXS0118067395), JST PRESTO (Grant No. JPMJPR245C), research granted from Murata Science and Education Foundation, and JST ASPIRE (Grant No. JPMJAP24C1). A part of this study was conducted in Nanotechnology Hub in Kyoto University, supported by "Advanced Research Infrastructure for Materials and Nanotechnology in Japan (ARIM)" of MEXT (Proposal No. JPMXP1222KT2501).

# Data availability

The data that support the findings of this study are available from the corresponding author upon request.